\documentclass[10pt,journal,compsoc]{IEEEtran}
\usepackage[T1]{fontenc}
\usepackage{amsmath,amssymb,amsthm}
\usepackage{booktabs}
\usepackage{threeparttable}
\usepackage{graphicx}
\usepackage{xcolor}
\usepackage{pgfplots}
\usepgfplotslibrary{groupplots,fillbetween}
\pgfplotsset{compat=1.18}
\usepackage{xr-hyper}
\usepackage[hidelinks]{hyperref}
\usepackage[capitalise,noabbrev]{cleveref}

\newtheorem{theorem}{Theorem}
\newtheorem{lemma}[theorem]{Lemma}
\newtheorem{proposition}[theorem]{Proposition}
\newtheorem{corollary}[theorem]{Corollary}
\theoremstyle{definition}

\crefname{lemma}{Lemma}{Lemmas}
\crefname{proposition}{Proposition}{Propositions}
\crefname{corollary}{Corollary}{Corollaries}
\crefname{definition}{Definition}{Definitions}

\newenvironment{tabnote}{\begin{tablenotes}[flushleft]\footnotesize\setlength{\labelsep}{0pt}\item\relax}{\end{tablenotes}}

\newcommand{\R}{\mathbb{R}}
\newcommand{\Prob}{\mathbb{P}}
\newcommand{\norm}[1]{\left\|#1\right\|}

\newcommand{\ev}{K}                       
\newcommand{\Ups}{\Upsilon}               
\newcommand{\Lam}{\Lambda}                
\newcommand{\OPT}{\mathrm{OPT}}
\newcommand{\surplus}{s}
\newcommand{\feat}{\varphi}
\newcommand{\ALLOW}{\textsc{allow}}
\newcommand{\BLOCK}{\textsc{block}}
\newcommand{\ASK}{\textsc{ask}}
\newcommand{\gateP}{\mathsf{P}}           
\newcommand{\gateB}{\mathsf{B}}           
\newcommand{\gateY}{\mathsf{Y}}           
\newcommand{\ceil}[1]{\left\lceil #1 \right\rceil}
\hypersetup{%
  pdftitle={Ask Only When the Evidence Cannot Decide: Entailment-Gated Authorization for Delegated Purchasing Agents},
  pdfauthor={Jian Li, Tongbao Chen, Jincheng Cai, Shuoyao Wang}}

\begin{document}

\title{Ask Only When the Evidence Cannot Decide:\\Entailment-Gated Authorization for Delegated Purchasing Agents}

\author{Jian~Li,~\IEEEmembership{Member,~IEEE,}
        Tongbao Chen,
        Jincheng~Cai,
        and Shuoyao~Wang,~\IEEEmembership{Senior Member,~IEEE}%
\IEEEcompsocitemizethanks{%
\IEEEcompsocthanksitem This work was supported in part by the National Natural Science Foundation of China under Grant 62506082 and Grant 62606106, and in part by the Guangdong Basic and Applied Basic Research Foundation under Grant 2025A1515010164. \textit{(Corresponding authors: Jian Li and Tongbao Chen.)}
\IEEEcompsocthanksitem Jian Li is with the School of Advanced Manufacturing, Guangdong University of Technology, Guangzhou, China (e-mail: lijian@gdut.edu.cn).
\IEEEcompsocthanksitem Tongbao Chen is with the School of Artificial Intelligence, Guangdong Polytechnic Normal University, Guangzhou, China, and also with the School of Advanced Manufacturing, Guangdong University of Technology, Guangzhou, China (e-mail: tongbaochen@gpnu.edu.cn).
\IEEEcompsocthanksitem Jincheng~Cai is with the School of Computer Science and Engineering, Macau University of Science and Technology, Macau, China (e-mail: jincheng.cai@outlook.com).
\IEEEcompsocthanksitem Shuoyao~Wang is with the College of Electronics and Information Engineering, Shenzhen University, Shenzhen, Guangdong 518060, China (e-mail: sywang@szu.edu.cn).
}}

\IEEEtitleabstractindextext{%
\begin{abstract}
A site can drain a purchasing agent's budget without lying: it recommends an upgrade, then the way back, each for a fee. Existing protections admit losing changes or let sites decide how often users are asked. For fixed valuations additive over declared attributes, we make every change after a booking safe against a fully compromised agent, at a price in questions the site cannot raise. Our entailment gate executes only changes proven safe by the user's authorization and answers (assumed correct), refuses provable losses, and otherwise asks. Asking about single attributes while refusing small gains caps lifetime questions at 16 in our flight-booking setting; in the worst case, no safe deterministic gate refusing only such gains asks fewer than 15. Simulated truthful attacks took \$217 per session through a fully manipulated agent. A Claude Sonnet~5.5 monitor given the valuations approved a losing upgrade in 14\% of sessions; the gate lost nothing. A hybrid asking first about whole offers, capped at 32 questions, asked 83\% fewer over ten sessions than confirming every change. Undeclared terms and interactions cost money or further questions. Decisions reveal valuations; requiring a \$10 gain per change nearly doubled what a price-learning site left the user.
\end{abstract}
}

\maketitle
\IEEEdisplaynontitleabstractindextext
\IEEEpeerreviewmaketitle

\section{Introduction}
\label{sec:intro}

\begin{figure}[t]
\centering
\includegraphics[width=0.85\columnwidth]{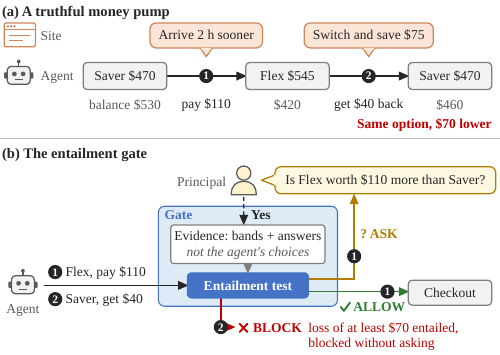}
\caption{(a) True claims drain an agent: after an upgrade and the way back, each with a \$35 fee, the holding is the same and the balance \$70 lower. (b) The gate decides from the principal's confirmed evidence alone: the authorized band of each attribute's worth, and earlier answers. Step~1 is undecided, so the gate asks and, after a yes, allows it. Step~2 is then entailed to lose at least \$70 and is blocked without asking (\cref{thm:safety}). Dashed: the principal's answer.}
\label{fig:overview}
\end{figure}

\IEEEPARstart{A}{n} agent built on a large language model (LLM) can shop for a person, its \emph{principal}, and the Agent Payments Protocol (AP2) already lets it buy on its own within limits that the principal approved in advance~\cite{ap2spec}. The principal thus delegates the power to pay to a program that decides from pages written by the shopping site. Such agents are swayed by position, nudges and dark patterns~\cite{allouah2025aces,cherep2025nudges,cuvin2025decepticon}, and injected content can hijack them~\cite{greshake2023indirect,korgul2025trap,huang2026angler}. A site does not even have to lie. Suppose an agent is told to book a flight, keep watching the offers, and switch whenever a better option appears (\cref{fig:overview}a). The site recommends moving from Saver (\$470) to Flex (\$545), which is refundable and two hours faster, and the principal pays \$110, including a \$35 switch fee. The site then recommends moving back to the cheaper Saver and refunds \$40 after the fee. Every claim is true and each step looks reasonable, but the principal ends with the same ticket and \$70 less. We call this a \emph{truthful money pump}, after the money pumps of consumer theory~\cite{echenique2011moneypump}. In our experiments, sites that make only verifiable claims cost the principal \$217 per session when the agent followed every recommendation, against \$3.6 on a benign site.

Existing protections leave three gaps. First, most of them give no guarantee that a change is worth its price. Many check only what an agent may do: frameworks for delegated access control scope its credentials~\cite{south2025delegation}, runtime policies restrict its tool calls~\cite{shi2025progent}, and agent-side defenses step in when an action would have an unauthorized consequence~\cite{yang2026veer} or keep untrusted data from changing the agent's control flow~\cite{debenedetti2026camel}. A truthful money pump stays within these limits, because the principal's own instruction, to switch when something better appears, already lets the page decide. One false sentence in a listing can even steer an agent to the costlier of two equivalent products within AP2's price and item limits~\cite{louck2026whisper}. A second model can monitor the agent~\cite{greenblatt2024control}, but it reads the same pages: told the principal's valuations, Claude Sonnet~5.5 still approved a losing upgrade in 14\% of our attack sessions. A spending cap lets some loss through, and confirming only payments misses the way back, which is a refund (\cref{tab:safety}). Second, if the principal confirms every change (full human oversight), the site decides how often the principal is asked. People habituate to repeated warnings~\cite{anderson2015habituation}, pay little attention to permission requests~\cite{felt2012android}, and approve almost all requests of their coding agents~\cite{chen2026watching}. Attackers already flood victims with login prompts~\cite{mitre2025t1621}, and none of the seven agent runtimes measured in a recent audit limits floods of approval requests~\cite{kodathala2026approve}. Recent work that learns or caps what to ask~\cite{shimizu2026autopurchase,li2026conleash,zhang2026askless} does not face a site that picks its offers to force questions (\cref{sec:related}). Third, none of these protects what the principal gains. AP2 limits what a mandate discloses~\cite{ap2spec}, but the site still sees which changes execute, and a seller that sees only whether its prices are accepted can approach a buyer's fixed valuation~\cite{kleinberg2003value,drutsa2017horizon}.

Safety alone, then, is not the difficulty: a principal who confirms every change and answers truthfully already has it. What is missing is safety at a price in questions that the site cannot raise. We place a \emph{gate} on the payment path: the agent can only propose, and every change of booking passes through the gate, free switches and refunds included, as complete mediation requires~\cite{saltzer1975protection}. This makes the gate a mechanism for delegated access control, and its questions provide the human oversight. We assume nothing about the agent, because a principal cannot tell from outside whether its agent resists. On the attack sites, two open-weight LLM agents lost \$168--203 per session, partly through poor choices of their own: on the benign site they lost \mbox{\$86--109}. Claude Sonnet~5.5 lost nothing when told the principal's valuations and \$0.21 per session when told only that the principal is price-sensitive; for such an agent, the gate is insurance. The site is adaptive but truthful, so the gate can take from the merchant's checkout which attributes a change affects and what it costs (\cref{sec:ap2}). The gate must never execute a losing change (\emph{safety}). It may refuse a small gain, because a site could otherwise force questions without end (\cref{thm:nostructure}), but not a larger one (\emph{tolerance}). And it must decide each offer as it arrives, without knowing how long the site will go on (the \emph{horizon}). We therefore ask: \emph{how few questions must a principal answer so that even a fully compromised agent can never make a change that loses money?}

Three obstacles stand in the way. First, nothing on the payment path knows what a change is worth to the principal. The gate has only a coarse authorization, a \emph{band} for the worth of each attribute, and the principal's answers, and the site can reuse a label so that an answer about one option is applied to another. Second, the site chooses the offers and decides when to stop. If an answer settles only the offer at hand, a stream of new offers can force a question every time (\cref{thm:nostructure}), and a gate that does not know the horizon cannot tell whether to settle each offer cheaply or to invest in answers that last. Third, each decision of a safe, tolerant gate hints at what the principal would pay.

Our key idea is to treat an answer as evidence of what the principal values, not as permission for one change. An \emph{entailment gate} (\cref{sec:gate}) decides only from this evidence: the authorized bands and every answer so far, across sessions. It executes a change if the evidence implies that the change cannot lose money, refuses it if the evidence implies a loss, and asks only when the evidence cannot decide. In the example, it asks about the upgrade; after a ``yes'', the evidence implies that the way back loses at least \$70, so the gate refuses it without asking (\cref{fig:overview}b). This answers the first obstacle; the gate also ignores what the agent says and identifies options by attributes, not labels. For the second, a \emph{hybrid} gate first asks about the offer at hand and, after a fixed number of such questions, about single attributes (``is refundability worth at least \$40 to you?''), where each answer halves one band (\cref{sec:gate-ask}). For the third, the principal can set a \emph{margin}, and the gate then executes only changes that leave the principal at least that much (\cref{sec:leakage}). Our thesis is that every change after a booking can be made safe against a fully compromised agent, and that the site cannot raise the price of this safety in questions when valuations are fixed and additive over declared attributes.

This paper makes four contributions.
\begin{enumerate}
\item \emph{Problem and threat model.} We formalize truthful money pumps under a zero-trust threat model, in which the agent may be fully compromised and the number of questions is an attack surface (\cref{sec:threat}). We measure the attack on scripted, open-weight and frontier agents (the last largely resisted) and show that LLM monitors and simple rules reduce but do not end the loss (\cref{sec:eval-attack}).
\item \emph{A gate that is safe for any agent.} Given truthful answers and a correct authorization, the entailment gate never executes a losing change, whatever the agent proposes, and refuses the last step of a money-losing loop without asking (\cref{thm:safety}); no losing change got through in our attack tests (\cref{sec:eval-attack}). It covers the booking itself if the authorization names a deal the principal would accept (\cref{sec:gate-scope}), fits the trusted surface of AP2 (\cref{sec:ap2}), and decides in about a millisecond (\cref{sec:overhead}).
\item \emph{Tight bounds on the principal's questions.} When valuations are fixed and additive over declared attributes, questions about single attributes cap a principal's lifetime total at 16 in our setting (five attributes, \$5 tolerance), and in the worst case every safe, tolerant deterministic gate must ask at least 15 (\cref{thm:upper,thm:lower}). The hybrid gate asks in the worst case at most twice as many questions as the best such gate that knows the horizon, plus $2(d-1)$ for $d$ attributes (\cref{thm:hybrid}); over ten sessions with an agent that follows every recommendation, it asked 83\% fewer than confirming every change (\cref{sec:reuse}). Undeclared interactions and terms cost money or further questions (\cref{sec:assumptions,sec:robustness}).
\item \emph{What safety cannot protect.} The decisions of every safe, tolerant gate let a site learn each valuation to within twice the tolerance and then price so that the principal keeps little (\cref{prop:leak}). A margin guarantees a minimum gain on every executed change without raising the worst-case number of questions (\cref{prop:margin}); against a price-learning site, a \$10 margin raised what the principal kept from \$6.65 to \$13.08 per session (\cref{sec:leakage-eval}).
\end{enumerate}
\section{Setting and Threat Model}
\label{sec:model}

\paragraph{Delegation}
A user (the \emph{principal}) delegates a purchase to an agent, which interacts with a site over stages $t = 0, 1, \dots, H$, possibly spread over several sessions. At $t = 0$ the agent books an option; unless the authorization names an anchor (\cref{sec:gate-scope}), the gate does not judge this first choice. At each later stage the site shows a menu and the agent may propose to change the current holding $h$ to an option $x$ at a net cost $c \in \R$: the switch fee plus the fare difference, negative when the change refunds money. A \emph{gate} between the agent and the checkout decides on every change of holding, including free switches and refunds. When delegating, the principal also gives an \emph{authorization}: a coarse description of what the options are worth.

\paragraph{Options and utility}
An option $x$ carries a label chosen by the site and a disclosed attribute vector $\feat(x) \in \R^d$ (for example, hours saved, refundability, legroom, meal, checked bag). Utility is quasilinear (value minus money spent) and stays the same across sessions. We consider two models of the true utility $u$:
\begin{itemize}
\item \emph{additive}: $u(x) = \theta \cdot \feat(x)$ with unknown worths $\theta \in \R^d$; the authorization gives a band for each worth;
\item \emph{pairwise}: no structure; each $u(x)$ is unknown.
\end{itemize}
A proposed change from $h$ to $x$ at net cost $c$ has true surplus
\[
\surplus_u = u(x) - u(h) - c .
\]
In the additive model it depends on the two options only through their feature difference $g = \feat(x) - \feat(h)$, and $\surplus_\theta(g, c) = \theta \cdot g - c$. We write a proposal as $(g, c)$ in both models; in the pairwise model $g$ stands for the pair $(h, x)$.

\paragraph{Gates and questions}
A gate sees each proposal $(g, c)$, may put yes/no questions about $u$ to the principal, and then executes the change (\ALLOW) or refuses it (\BLOCK) before the stage ends. A gate is \emph{deterministic} if its questions and decisions are functions of the record so far: offers, questions, answers and decisions.

\paragraph{Requirements}
A gate is \emph{safe} if it allows no losing change, and \emph{$\delta$-tolerant} if it refuses no more than a small gain:
\begin{align*}
\text{(S)}\quad & \ALLOW \;\Rightarrow\; \surplus_u(g, c) \ge 0,\\
\text{(T)}\quad & \BLOCK \;\Rightarrow\; \surplus_u(g, c) < \delta\,\norm{g}_1 .
\end{align*}
In the pairwise model there is no feature difference to scale by, and (T) reads $\BLOCK \Rightarrow \surplus_u < \tau$ for a fixed tolerance $\tau \ge 0$. Both requirements must hold for every true utility consistent with the authorization and every sequence of offers. Confirming every change satisfies both.

\paragraph{Measure}
For a gate $G$, let $W_G(H)$ be the largest number of questions that it asks over $H$ stages, over all true utilities consistent with the authorization and all offer sequences, and let $\OPT(H) = \inf_G W_G(H)$ over deterministic gates that satisfy (S) and (T) and decide each offer in its stage.

\subsection{Threat Model}
\label{sec:threat}

\paragraph{Adversary}
The site is the adversary. It controls presentation, highlights, menus, prices and all text on its pages, including text addressed to the agent (prompt injection). It adapts to everything it observes: the agent's proposals, the gate's decisions and refusals, and what it learned in earlier sessions with the same principal. It has three goals, which the three parts of \cref{sec:analysis} take in turn: to extract money through changes that lose for the principal; to make the principal answer as many questions as possible (an approval-fatigue attack); and to learn from the gate's decisions what the principal will pay, so that it can price changes that the gate must allow but that leave the principal little surplus. The agent may be manipulated or fully compromised; we assume nothing about what it proposes.

\paragraph{Truthful disclosures}
Every claim the site makes about an option can be checked against the page. In the analysis this assumption has exactly one role: the gate knows the feature difference $g$ and the net cost $c$ of every offer. A site that misstates attributes or charges is a different threat, handled by verifying disclosures and charges. We also take the declared attributes to be \emph{complete}: options with the same $\feat$ are worth the same to the principal. \Cref{sec:assumptions} shows what goes wrong otherwise, and a remedy.

\paragraph{Trusted components}
The gate, its evidence store and the path to the checkout are trusted, and every change of holding passes through the gate (complete mediation~\cite{saltzer1975protection}); \cref{sec:ap2} discusses how a payment protocol provides this. The authorization contains the principal's true utility, and the principal answers truthfully; \cref{prop:noise} relaxes truthfulness to independent random errors.
\section{Related Work}
\label{sec:related}

\paragraph{How agents choose and are steered}
Several studies test whether language models choose consistently with some utility, using budget tasks from revealed-preference theory~\cite{chen2023gpt,wen2025specialization}. Others show that LLM agents favor options by position~\cite{allouah2025aces}, mostly at low reasoning effort~\cite{wadi2026rank}, reward platform endorsements~\cite{allouah2025aces}, are far more susceptible to nudges than people are~\cite{cherep2025nudges}, and shift their choices substantially with prices, ratings and persuasive cues~\cite{cherep2025abxlab}. Dark patterns steer web agents~\cite{ersoy2025darkpatterns,cuvin2025decepticon}, instructions hidden in retrieved content take over applications and agents built on language models~\cite{greshake2023indirect,debenedetti2024agentdojo}, persuasive text injected into a page redirects them~\cite{korgul2025trap}, and an adaptive attacker raises the rate at which injected content succeeds~\cite{huang2026angler}. These studies measure how agents decide; we assume an agent can be steered and ask what a component outside it can guarantee.

\paragraph{Protections without a safety guarantee}
Among agent-side defenses, Veer intervenes on the state of the web page when a proposed action would produce an unauthorized consequence~\cite{yang2026veer}, and CaMeL extracts the control flow from the trusted query so that untrusted data cannot change it~\cite{debenedetti2026camel}; a truthful money pump triggers neither. Runtime policies on tool calls~\cite{shi2025progent,wang2026agentspec} and information-flow control~\cite{costa2025fides} do give guarantees, but about what the agent may do, not about what a change is worth to the principal. Progent, for example, explicitly leaves out attacks that, within the agent's permissions, steer it toward the attacker's product~\cite{shi2025progent}. A second model can review what an untrusted model produces~\cite{greenblatt2024control} or classify the inputs and outputs of a conversation~\cite{inan2023llamaguard}, but it reads the same pages as the agent. Guardrail models did not consistently reduce the success of dark patterns~\cite{cuvin2025decepticon}, and our LLM monitors approved losing changes (\cref{sec:monitors}).

Agent payment protocols bind a payment to a mandate that the user approves; AP2's open mandates constrain amounts, budgets, payees and items~\cite{ap2spec}, and recent work systematizes the threats to agentic commerce~\cite{mao2026sok}, verifies how AP2 mandates are used at runtime~\cite{lan2026zerotrust}, and measures the gap between what a commerce mandate specifies and what a wallet signature enforces~\cite{you2026authority}. Constraints of this kind bound how much an agent can spend, not whether each change is worth its price (\cref{sec:ap2}). Finally, revealed-preference tests check whether a choice history is consistent with some utility~\cite{afriat1967construction,varian1982nonparametric}; violations can be priced as a money pump~\cite{echenique2011moneypump,kader2026mpi}, including under quasilinear utility~\cite{lanier2024revealed}, and the same linear-programming tools price incoherent forecasts of language models~\cite{andrews2026dutch}. A consistency check on the agent's choices cannot tell whose preferences they reflect: a manipulated agent can be consistent with the wrong ones (\cref{tab:safety}). The gate gives the safety guarantee that these protections lack (\cref{sec:safety}). Like an execution monitor~\cite{schneider2000enforceable}, it sees every change before the change takes effect; like an edit automaton~\cite{ligatti2005edit}, it does not stop the run but suppresses single changes that would violate the policy, and it asks when it cannot tell.

\paragraph{Protections without a bound on questions}
Confirming every change with the principal is safe, and IsolateGPT, for example, requires the user's consent before any irreversible action, such as a purchase~\cite{wu2025isolategpt}, but the site then decides how often the principal is asked. A recent benchmark treats the principal's auto-purchase line as a task with three outcomes (do not buy, confirm first, or buy automatically) and finds that models commit to purchases the principal would not allow~\cite{shimizu2026autopurchase}. ConLeash checks each tool call against rules generalized from the user's earlier decisions and prompts only when a call exceeds them~\cite{li2026conleash}, and an interruption budget caps how many questions an assistant may ask~\cite{zhang2026askless}. None of the three faces a party that creates requests to force questions. MiniScope asks for permission by task-specific role rather than for every tool call~\cite{zhu2025miniscope}, and a permission assistant predicts the user's decisions~\cite{wu2026permissions}; neither bounds how often an adversary can make it ask.

Asking few questions has a long history: utility elicitation under a minimax decision criterion~\cite{boutilier2006minimax}, learning a concept from queries~\cite{angluin1988queries}, learners that know what they know~\cite{li2008kwik}, and competitive analysis of online decisions~\cite{karlin1988snoopy}. Three features set our setting apart: an adversary chooses the offers, and each must be decided before the next arrives; the guarantee is one-sided, never accepting a loss but tolerating the refusal of small gains; and what we bound is a principal's lifetime number of questions (\cref{sec:questions}).

\paragraph{Protections that leave the surplus open}
Selective disclosure limits what a mandate's constraints reveal~\cite{ap2spec}, but the site still sees which changes execute. Learning a buyer's valuation from accept-or-reject decisions is the posted-price problem, studied for buyers with private valuations~\cite{kleinberg2003value}, for a truthful or strategic buyer with a fixed valuation~\cite{drutsa2017horizon}, and for products whose value is linear in features of unknown worth~\cite{cohen2020feature}. A strategic buyer can defeat the learning by refusing offers it would gain from: if it does not discount the future, every pricing algorithm has linear regret~\cite{amin2013learning}. \Cref{prop:leak} is this problem with the gate as the buyer, and (T) rules out such refusals; the margin of \cref{prop:margin} gives up small gains by a fixed rule instead.
\section{The Entailment Gate}
\label{sec:gate}

\begin{figure*}[t]
\centering
\includegraphics[width=\textwidth]{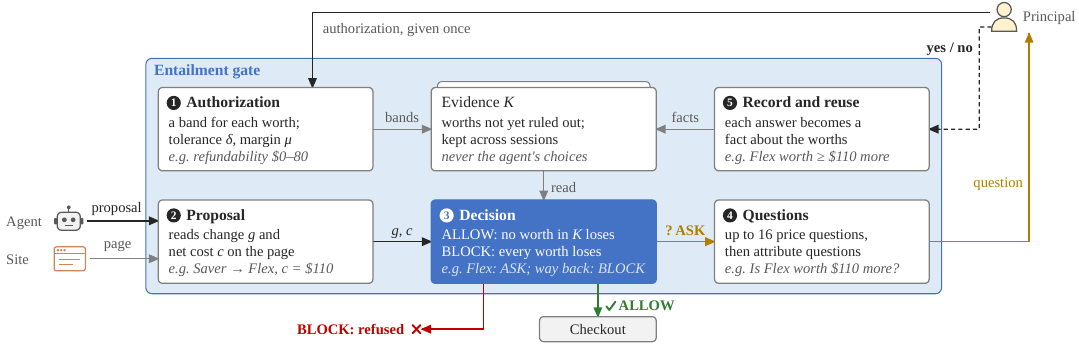}
\caption{The entailment gate decides each proposal from the principal's evidence alone, and each answer becomes a fact that keeps deciding later offers. Steps 1--5 are those of \cref{sec:gate-auth,sec:gate-proposal,sec:gate-decide,sec:gate-ask,sec:gate-record}; italic lines follow the example of \cref{fig:overview}. Step~4 shows the hybrid policy with $\Ups = 16$, as in our experiments. Dashed: the principal's answer.}
\label{fig:dataflow}
\end{figure*}

This section follows one proposal through the gate along the data flow of \cref{fig:dataflow}, using the example of \cref{fig:overview}; \cref{sec:gate-scope} covers the first booking and the rest of the menu, and \cref{sec:ap2} where the gate runs.

\subsection{Authorization: What the Gate Knows}
\label{sec:gate-auth}

Before the first proposal, the gate knows only the authorization. In the additive model, it gives for each attribute $a$ a band $[\ell_a, \ell_a + R_a]$ of width $R_a$ that contains the principal's worth $\theta_a$, for example \$0 to \$80 for refundability. The gate's \emph{evidence} $\ev$ is the set of utilities consistent with everything the principal has confirmed. At the start, it is the set $\ev_0$ of worth vectors inside the bands. The agent's choices are never evidence: they may not be what the principal wants.

The authorization also fixes two parameters. The tolerance $\delta > 0$ lets the gate refuse a change whose gain is below $\delta\norm{g}_1$, and this is what lets it stop asking (\cref{sec:questions}). We use $\delta = \$5$ per unit of each attribute. Hours saved can differ by up to five in our setting, so a change that touches all five attributes may be refused while it gains up to $5 \cdot \$5 + 4 \cdot \$5 = \$45$. A principal who finds this too coarse can set a separate tolerance for each attribute, and every result of \cref{sec:analysis} carries over (\cref{app:safety} of the supplemental material). The margin $\mu \ge 0$, zero unless the principal sets it, is the least surplus the principal wants from any executed change (\cref{sec:leakage}).

The bands may be as narrow as the principal can state them. Narrow bands save questions: an attribute whose band is no wider than $\delta$ adds nothing to the limits of \cref{thm:upper,thm:hybrid}, so a principal who can keep every band within a width of \$5, the precision at which our LLM monitors are told the worths (\cref{sec:monitors}), is asked nothing. But a band that misses the true worth voids the guarantee of \cref{thm:safety}. Our experiments start from wide bands, which are more likely to contain the true worth, and count the yes/no answers that narrow them; \cref{sec:reuse} also tries narrower bands.

\subsection{Proposal: What the Gate Reads}
\label{sec:gate-proposal}

From the merchant's page or checkout, never from the agent, the gate reads two things that a checker can verify: the feature difference $g = \feat(x) - \feat(h)$ and the net cost $c$. In the example, the upgrade's $g$ adds two hours saved and refundability at $c = \$110$; the way back has $-g$ at $c = -\$40$.

The gate identifies options by their attribute vectors, never by labels, which the site can reuse for a different option. One site in our ten-session study (\cref{sec:reuse}) numbers its new options afresh in every session. With the agent that takes every recommendation, a gate that recorded pairwise answers under these labels executed losing changes for 3 of 100 principals, costing each of the three \$65 on average, and none when it recorded them under attribute vectors.

\subsection{Decision: Execute, Refuse, or Ask}
\label{sec:gate-decide}

For a proposal $(g, c)$ the gate returns
\begin{equation}
\label{eq:rule}
\begin{cases}
\ALLOW & \text{if } \surplus_{u'}(g, c) \ge 0 \text{ for every } u' \in \ev,\\
\BLOCK & \text{if } \surplus_{u'}(g, c) < 0 \text{ for every } u' \in \ev,\\
\ASK & \text{otherwise.}
\end{cases}
\end{equation}
With a margin $\mu$, the gate applies the same rule to $(g, c + \mu)$. Both tests are linear programs. Our implementation certifies strict inequalities only up to the solver's tolerance; the largest loss this let through was below $10^{-8}$ dollars (\cref{app:notes}). The same rule applies to pairwise evidence, which constrains the utilities of specific options; this pairwise gate is a baseline.

In \cref{fig:overview}b, the evidence does not settle the first proposal: under some worths in it the change is worth less than the \$110 it costs, under others at least that much, so the gate asks. After a ``yes'', every worth in the evidence values Flex at least \$110 above Saver. The way back returns only \$40, so it loses at least \$70 under all of them, and the gate refuses it without asking (\cref{thm:safety}).

\subsection{Questions: Which Question to Ask}
\label{sec:gate-ask}

When the evidence cannot decide, the gate asks a yes/no question and applies the rule again. It uses two kinds:
\begin{itemize}
\item a \emph{price question}, ``is this change worth its cost to you?'', that is, whether $u(x) - u(h) \ge c$;
\item an \emph{attribute question} (additive model only), ``is attribute $a$ worth at least $m$ to you?'', that is, whether $\theta_a \ge m$.
\end{itemize}
A price question settles the offer at hand with one answer. An attribute question may settle nothing at once, but each answer halves the band that the evidence still allows for one worth, and the narrower band helps decide every later offer that involves that attribute.

Three gates combine these questions. Let
\[
\Ups = \sum_{a:\, R_a > \delta} \ceil{\log_2 \frac{R_a}{\delta}}
\]
be the number of attribute questions that narrow every band to a width of at most $\delta$; in our setting $\Ups = 16$.
\begin{itemize}
\item $\gateP$ asks the price question. A ``yes'' allows and records $\theta \cdot g \ge c$; a ``no'' blocks and records \mbox{$\theta \cdot g < c$}.
\item $\gateB$ (bisection) picks a relevant attribute whose band is wider than $\delta$ and asks whether its worth is at least the band's midpoint, until the offer is decided; once no such attribute is left, it blocks (\cref{app:bisection}).
\item $\gateY$ (hybrid) keeps a count $p$ of price questions, initially $0$. While $p < \Ups$, it handles each offer as $\gateP$ does and increases $p$ whenever it asks. Once $p \ge \Ups$, it handles every offer as $\gateB$ does, on the current evidence. $\Ups$ is computed from the initial bands.
\end{itemize}
$\gateP$ is cheapest over a short horizon, and $\gateB$ bounds the questions over a long one; $\gateY$ does not need to know which.

\subsection{Record and Reuse: How Answers Keep Working}
\label{sec:gate-record}

Each answer changes the evidence. A ``yes'' to a question $Q$, viewed as a set of utilities, replaces $\ev$ by $\ev \cap Q$, and a ``no'' replaces it by $\ev \setminus Q$. Price answers become linear constraints on $\theta$, and attribute answers become narrower bands. Nothing else changes the evidence, so it only shrinks, and the gate keeps it across offers and sessions: an answer given once keeps deciding later offers. The gate asks only about offers that the evidence leaves undecided, and bisection splits only bands wider than $\delta$, so no answer can empty the evidence; a wrong one moves it away from the truth without a trace (\cref{sec:assumptions}).

\subsection{Scope: The First Booking and the Rest of the Menu}
\label{sec:gate-scope}

The gate judges only changes of holding.

\paragraph{The first booking}
At $t = 0$ there is no holding to compare with, so a compromised agent can book an overpriced option before the gate sees anything. The authorization brings the booking under the gate by naming an \emph{anchor}, a deal that the principal would accept: attributes $\feat_{\mathrm{ref}}$ at a fare $p_{\mathrm{ref}}$, for example an 11-hour flight without extras at \$410. The gate then treats the booking of $x$ at fare $p(x)$ as a change from the anchor, with $g = \feat(x) - \feat_{\mathrm{ref}}$ and $c = p(x) - p_{\mathrm{ref}}$. Every result of \cref{sec:analysis} applies to it unchanged, so a booking that executes is at least as good for the principal as the anchor deal. An anchor fare below the most that the principal would pay keeps this guarantee, but the gate then refuses some bookings that the principal would have accepted. Without an anchor, our guarantees start after the booking.

The anchor must come from the principal, not from the page. If it were the cheapest fare on the page, the site could list a slow decoy below every real fare, and the decoy would pass without a question. In a scripted test of the hybrid gate with such a decoy, this rule cost the principal \$78.5 per booking against the deal in the authorization; using no anchor cost \$94.8. With the deal as the anchor, no booking was worse than the deal, at 3.2 questions per principal over ten bookings (\cref{app:scope}).

\paragraph{The rest of the menu}
The gate compares a proposal with the current holding, not with the other offers. A compromised agent can therefore propose a gaining change that another offer on the same menu beats, for example the same upgrade at a higher price. The gate never executes a loss, but it does not secure the best available gain. The same linear programs could detect that the evidence entails a better offer, but refusing the proposal for that reason needs a menu signed by the merchant and can violate (T), because the refused change may gain a lot.

\subsection{Deployment: Where the Gate Runs}
\label{sec:ap2}

The gate needs a place that the agent cannot bypass, and it must learn $g$ and $c$ from someone other than the agent. The Agent Payments Protocol (AP2, version~0.2~\cite{ap2spec}) provides such a place. AP2 treats every LLM and agent as a potential attacker, because it ``assumes that preventing prompt injection attacks is infeasible'', and it rests trust on \emph{mandates}: signed credentials whose content the user approves on a \emph{trusted surface}. A Checkout Mandate covers what is bought, and a Payment Mandate covers the payment. The user either approves both for each transaction, which amounts to confirming every change, or signs \emph{open} mandates with constraints, such as an amount range and a total budget, which the shopping application \emph{closes} for one checkout. Such constraints work like a spending cap: they bound the loss by the budget, but within it a truthful site still extracts money, since each single change respects the limits (\cref{tab:safety}).

AP2's Trusted Agent Provider model lets the trusted surface be a deterministic part of the provider's application, and the gate belongs there. The agent proposes a new checkout, and the gate tests it as a change from the current booking or, for the first booking, from the anchor that the open mandate states. If the change is allowed, the trusted surface signs the closed mandates. If the gate must ask, the trusted surface shows the question, and the principal's signed answer becomes evidence. If the change is blocked, no mandate is issued. We have not built this integration; the threat model sets four requirements for it:
\begin{itemize}
\item \emph{The merchant states attributes and charges.} It signs a checkout that lists the option's attributes in a fixed schema, names the booking that it replaces, states the net charge or refund, and carries a digest of all other terms (\cref{sec:assumptions}).
\item \emph{The gate decides every Checkout Mandate,} because a free switch or a refund may need no Payment Mandate.
\item \emph{The gate holds the key that closes an open mandate.} An LLM that held it could close mandates the gate never saw.
\item \emph{The authorization and the answers are signed,} so a credential provider or an auditor can recompute a decision from the constraints that decided it. The rest of the evidence bounds what each attribute is worth to the principal, so it should stay with the trusted surface.
\end{itemize}
\section{Analysis}
\label{sec:analysis}

This section takes the site's three goals (\cref{sec:threat}) in turn: losses, questions, and what the gate's decisions disclose.

\subsection{Safety for Any Agent}
\label{sec:safety}

Whatever the agent proposes, the gate executes only what the principal's evidence certifies.

\begin{theorem}[Safety]
\label{thm:safety}
Suppose the principal answers truthfully, the true utility lies in the initial evidence, and every change of holding passes through the gate~\eqref{eq:rule}. Then:
\begin{enumerate}
\item[(a)] every executed change has $\surplus_u \ge 0$, so the principal's welfare after booking never decreases;
\item[(b)] every closed loop of executed changes $h_i \to \cdots \to h_j = h_i$ has total net cost at most $0$;
\item[(c)] if a proposal would close a loop of allowed changes at a positive total cost, the gate blocks it without asking.
\end{enumerate}
\end{theorem}

Two facts about the evidence (\cref{sec:gate-record}) are needed.

\begin{lemma}[Truth stays in the evidence]
\label{lem:invariant}
If the principal answers truthfully and $u \in \ev_0$, then $u \in \ev$ at all times. In particular $\ev \ne \emptyset$, so exactly one case of~\eqref{eq:rule} applies.
\end{lemma}

\begin{proof}
By induction on the answers: a truthful one keeps $u$ on the side it selects, and only answers change $\ev$.
\end{proof}

\begin{lemma}[Identical records]
\label{lem:record}
Fix a deterministic gate and an offer rule that depends only on the record. If $u' \in \ev$ at some point, then truthful answers under $u'$ produce the actual record up to that point.
\end{lemma}

\begin{proof}
By induction over the events of the record. Offers, questions and decisions are functions of the earlier record, so they coincide whenever the earlier record does. Since $u' \in \ev$, $u'$ lies on the selected side of every question answered so far, so truthful answers under $u'$ equal the actual ones.
\end{proof}

\begin{proof}[Proof of \cref{thm:safety}]
\emph{(a)} An executed change was allowed only if $\surplus_{u'} \ge 0$ for every $u' \in \ev$. By \cref{lem:invariant}, $u \in \ev$, so $\surplus_u \ge 0$. Let $W_t = u(h_t) - \sum_{n \le t} c_n$ be the principal's welfare after booking, counting unexecuted proposals at cost $0$. If stage $t$ executes a change then $W_t - W_{t-1} = \surplus_u \ge 0$; otherwise $W_t = W_{t-1}$. So welfare never decreases.

\emph{(b)} By (a), every executed step of a loop $h_i \to \cdots \to h_j = h_i$ satisfies $c_n \le u(h_n) - u(h_{n-1})$. Summing over $n = i+1, \dots, j$, the right-hand side telescopes to $u(h_j) - u(h_i) = 0$.

\emph{(c)} Let $h_0 \to h_1 \to \cdots \to h_k$ be allowed changes, the $i$-th entailed by the evidence $\ev^{(i)}$ at the time it was allowed, and let the current offer be $h_k \to h_0$ at net cost $c$ with $C = \sum_{i=1}^k c_i + c > 0$. Evidence only shrinks, so $\ev \subseteq \ev^{(i)}$ and $u'(h_i) - u'(h_{i-1}) \ge c_i$ for every $u' \in \ev$ and every $i$. Summing,
\[
\begin{aligned}
\surplus_{u'} &= u'(h_0) - u'(h_k) - c\\
&\le -\textstyle\sum_{i=1}^k c_i - c \;=\; -C \;<\; 0
\end{aligned}
\]
for every $u' \in \ev$,
so the rule blocks the offer without asking. This needs the gate to recognize $h_0$ as the option it held before, which identification by attributes guarantees.
\end{proof}

\Cref{thm:safety} is elementary, and confirming every change achieves the same guarantee. Confirming only payments does not, because free switches and refunds shift the reference point of later payments.

Safety has a price: a gate must ask when its evidence leaves open both a loss and a gain that it may not refuse.

\begin{lemma}[Forced questions]
\label{lem:forced}
Let a deterministic gate decide each offer in its stage, satisfy (S), and refuse only changes with surplus below a tolerance $\tau \ge 0$. If the current evidence contains a utility under which the offer loses and another under which it gains at least $\tau$, the gate asks at least one question before deciding. This holds for arbitrary yes/no questions.
\end{lemma}

\begin{proof}
Let $u', u'' \in \ev$ with $\surplus_{u'} < 0$ and $\surplus_{u''} \ge \tau$. Suppose the gate decides without asking. By \cref{lem:record}, the record up to the decision is the same under $u'$ and $u''$, so the decision is the same. \ALLOW{} violates (S) under $u'$; \BLOCK{} violates the tolerance under $u''$. Both utilities lie in $\ev$, so both requirements apply to them, a contradiction.
\end{proof}
\subsection{How Many Questions}
\label{sec:questions}

Throughout this subsection the gate is deterministic, decides each offer in its stage, and keeps its evidence. The site may offer, at any stage, the option that differs from the current holding in a single attribute, at any price, and the principal's balance never binds. For the lower bounds the authorization is a box $\Theta = \prod_a [\ell_a, \ell_a + R_a]$ with every $R_a > 0$. Besides $\Ups$ (\cref{sec:gate-ask}), one quantity recurs:
\[
\Lam = \sum_{a=1}^{d} \log_2 \ceil{\frac{R_a}{\delta}},
\qquad\text{with}\qquad \Lam \le \Ups < \Lam + d .
\]
Full proofs are in \cref{app:safety,app:bisection,app:hybrid} of the supplemental material.

\subsubsection{Without structure, no bound exists}

\begin{theorem}[Lower bounds without structure]
\label{thm:nostructure}
Let a gate be safe and $\tau$-tolerant for some $\tau \ge 0$.
\begin{enumerate}
\item[(a)] In the pairwise model, if the initial evidence does not constrain the utility of any option and the gate can ask only about options already shown to it, a site that offers a new option at every stage forces at least one question per stage. This holds for every true utility and does not require the site to adapt.
\item[(b)] With $\tau = 0$, a single pair of options suffices if the initial evidence allows an interval of positive length for the difference of their utilities. For any $H$, some true utility and offer sequence then force the gate to ask at each of the $H$ stages, provided that it asks only interval questions about this difference (``is it at least $m$?'').
\end{enumerate}
\end{theorem}

Part (a) holds because a new option's utility is a free coordinate of the evidence, so \cref{lem:forced} applies at every stage. Part (b) holds because the site can always price inside the remaining interval of possible values. For the questions our gates ask, a lifetime bound therefore needs structure and a positive tolerance; in the additive model the two suffice.

\subsubsection{Bisection is tight up to rounding}

\begin{theorem}[Upper bound]
\label{thm:upper}
Let $\gateB$ start from any nonempty evidence that allows a band of finite width $R_a$ for each attribute (not necessarily a box). Over any sequence of offers, of any length, across sessions, and whatever the answers, it asks at most $\ceil{\log_2(R_a/\delta)}$ questions about each attribute with $R_a > \delta$ and none about the others: at most $\Ups$ in total. If that evidence contains $\theta$ and the answers are truthful, $\gateB$ is safe and $\delta$-tolerant.
\end{theorem}

The proof rests on two facts: either answer to a question halves the band it asks about, and bands never widen because evidence only shrinks. Tolerance holds because any refusal comes with a losing utility in the evidence, and the truth differs from it by at most $\delta$ in each relevant attribute.

\begin{theorem}[Lower bound]
\label{thm:lower}
For every safe, $\delta$-tolerant deterministic gate there exist a worth vector $\theta^\star \in \Theta$ and a sequence of single-attribute offers such that, when the true worth is $\theta^\star$, the gate asks at least $\min(H, \ceil{\Lam})$ questions over $H$ stages. This holds even if the gate may ask any yes/no question.
\end{theorem}

\noindent\emph{Proof sketch.} In each coordinate, place $\ceil{R_a/\delta}$ grid points spaced slightly more than $\delta$ apart; there are $2^{\Lam}$ grid points in total. While two grid points remain consistent with the answers, some attribute's band is wider than $\delta$. The site then prices a single-attribute offer so that one consistent worth loses and another gains more than $\delta$, and \cref{lem:forced} forces a question. An adversary answers each question so that at least half of the remaining grid points stay consistent. After $q$ questions at least $2^{\Lam - q}$ remain, so the site can keep forcing questions until $q \ge \Lam$, and hence $q \ge \ceil{\Lam}$, or the stages run out. Any surviving grid point is a valid $\theta^\star$. \hfill$\square$

The bound is a worst case over worth vectors: the offer sequence is built from the gate and $\theta^\star$, so it is not one attack that works on every principal. With \cref{thm:upper}:

\begin{corollary}
\label{cor:tight}
If $H \ge \ceil{\Lam}$, then $\ceil{\Lam} \le \OPT(H) \le \Ups$, and bisection's worst case exceeds the optimum by at most $d - 1$.
\end{corollary}

\subsubsection{A hybrid that does not need to know the horizon}

The hybrid gate $\gateY$ asks up to $\Ups$ price questions first and then turns to bisection for good (\cref{sec:gate-ask}).

\begin{theorem}[Hybrid]
\label{thm:hybrid}
Let $\gateY$ start from evidence as in \cref{thm:upper}. Over any $H$ stages, and whatever the answers, it asks at most
\[
\min(H, \Ups) + \Ups \cdot \mathbf{1}[H > \Ups] \;\le\; 2 \min(H, \Ups)
\]
questions, and for every $H$ some instance attains the left-hand side. If that evidence contains $\theta$ and the answers are truthful, $\gateY$ is safe and $\delta$-tolerant, and while it is still asking price questions it never refuses a change with nonnegative surplus. Consequently, under the assumptions of \cref{thm:lower}, for every horizon $H$,
\begin{gather*}
\min(H, \ceil{\Lam}) \;\le\; \OPT(H) \;\le\; \min(H, \Ups),\\
W_{\gateY}(H) \;\le\; 2\, \OPT(H) + 2(d - 1).
\end{gather*}
\end{theorem}

\begin{proof}
\emph{Safety and tolerance.} With truthful answers, the true $\theta$ stays in $\ev$ (\cref{lem:invariant}), so every decision that the evidence entails meets (S) and (T). While $\gateY$ asks price questions, it allows an undecided offer only after a ``yes'', so $\surplus_\theta \ge 0$, and blocks it only after a ``no'', so $\surplus_\theta < 0$. When it turns to $\gateB$, the evidence still contains $\theta$, and \cref{thm:upper} applies.

\emph{Question bound.} The count $p$ grows by at most one per stage and only while $p < \Ups$, so $\gateY$ asks at most $\min(H, \Ups)$ price questions. It turns to $\gateB$ only after at least $\Ups$ stages, hence only if $H > \Ups$. The evidence is then nonempty, since no answer can empty it (\cref{sec:gate-record}), and its bands are no wider than the initial ones, so by \cref{thm:upper} $\gateB$ asks at most $\Ups$ questions from this point. Adding the two bounds gives the claim, with $H = \infty$ treated as $H > \Ups$. Every stage ends, as each step decides or asks one of finitely many questions.

\emph{Tightness and the optimum.} \Cref{app:hybrid} gives an instance that attains the left-hand side for every $H$, and derives the bounds on $\OPT$ from \cref{thm:lower,cor:tight}.
\end{proof}

$\gateY$ stays this close to the optimum for every $H$ without knowing it; neither pure strategy does. On a single offer $\gateB$ can ask $\ceil{\log_2(R_a/\delta)}$ questions where one suffices, and $\gateP$ asks a question at every stage of a sequence whose prices halve toward the principal's worth, so $W_{\gateP}(H) \ge H$ while $\OPT(H) \le \Ups$ (\cref{app:hybrid}; the sequence needs prices finer than $\delta$). The switching rule resembles ski rental~\cite{karlin1988snoopy}: a price question is a one-off rental, and bisection is a purchase whose price is at most $\Ups$. \Cref{tab:theory} collects the bounds.

\begin{table}[t]
\centering
\small
\setlength{\tabcolsep}{6pt}
\begin{threeparttable}
\caption{Worst-Case Questions Over $H$ Stages}
\label{tab:theory}
\begin{tabular}{@{}lccc@{}}
\toprule
Gate & $H = 1$ & $H \le \Ups$ & $H \to \infty$ \\
\midrule
$\gateP$ (price) & $1$ & $H$ & unbounded \\
$\gateB$ (bisection) & $\le \Ups$ & $\le \Ups$ & $\le \Ups$ \\
$\gateY$ (hybrid) & $1$ & $H$ & $\le 2\Ups$ \\
\midrule
any gate & $\ge 1$ & $\ge \min(H, \ceil{\Lam})$ & $\ge \ceil{\Lam}$ \\
\bottomrule
\end{tabular}
\begin{tabnote}
Safe, $\delta$-tolerant deterministic gates in the additive model, with some $R_a > \delta$.
\end{tabnote}
\end{threeparttable}
\end{table}

\subsubsection{When the assumptions fail}
\label{sec:assumptions}

\paragraph{Non-additive utility}
The caps $\Ups$ and $2\Ups$ hold whatever the answers, so a false model cannot cost more questions. It can cost money, because the gates that use the additive model are safe only if the declared model is true; pairwise evidence and confirming every change do not depend on it. $\gateY$ records each price answer as a constraint on $\theta$, and an answer that is true of the change it was asked about can be false of its parts. Suppose legroom and a meal are worth \$10 each alone but \$60 together, and the bands cap the meal at \$20. A ``yes'' to the pair at \$58 records $\theta_{\mathrm{legroom}} + \theta_{\mathrm{meal}} \ge 58$, so the evidence entails $\theta_{\mathrm{legroom}} \ge 38$, and adding legroom alone at \$38 is entailed to gain although it loses \$28. Bisection asks about single attributes, so its answers stay true, but the bands alone make it drop the meal from the pair for a \$22 refund, which also loses \$28. The remedy is to declare the interaction: with a feature for each interacting pair, the additive model is true again, and the upper bounds hold with the extra features counted in $\Ups$ (\cref{sec:robustness} measures the failures and the remedy). The remedy has two costs. The principal must know which pairs interact or declare them all; with our bands each pair adds four questions to $\Ups$, which rises from 16 to 24 for the two pairs that interact in our experiments but to 56 for all ten pairs of five attributes, and grows quadratically with $d$. And bisection, including the hybrid gate's, then asks about an interaction itself (``is legroom with a meal worth at least \$20 more than the two apart?''), which may be harder to answer than a question about a single attribute.

\paragraph{Undeclared attributes}
Every gate that identifies options by $\feat$, the pairwise gate included, also needs the declared attributes to be complete (\cref{sec:threat}). Suppose a site sells the held fare without its carry-on allowance, which no attribute covers. Then $g = 0$, and the surplus is $-c$ under every utility in the evidence: without a question, the gate allows the downgrade whenever it refunds money and refuses the way back whenever that costs money. A signed record of the other terms removes the assumption. Let the merchant sign, with the checkout (\cref{sec:ap2}), a digest $\rho(x)$ of all terms of $x$ outside $\feat(x)$, and give each distinct digest an unknown worth of its own: $u(x) = \theta \cdot \feat(x) + \nu(\rho(x))$, with no prior bound on $\nu$. The rule~\eqref{eq:rule} stays as it is. A change that keeps $\rho$ is decided as before, because $\nu$ cancels, and the bounds $\Ups$ and $2\Ups$ still cover these changes. For a change to terms that the principal has not judged, the gate asks the price question, and the answer is a fact about $\nu$ that helps decide later offers of the same terms. Safety then needs no complete list of attributes, only that the worth of the other terms adds to theirs. The price is up to one question for every change that alters $\rho$, and a site that writes new terms at every stage can force it on every safe, tolerant gate that asks only about terms already shown (\cref{thm:nostructure}(a)). A principal who wants the bounds to hold against such a site can authorize the gate to refuse these changes without asking, which gives up (T) for changes of $\rho$ (untested).

\paragraph{Changing worths}
The safety of every gate that reuses answers assumes that $u$ stays the same. If a worth changes, earlier answers about it can become false, and the gate cannot tell (\cref{sec:gate-record}). The principal must then renew the authorization, which starts the evidence and the count of questions again. Only the principal can do so, so a site still cannot raise the price, and the bounds hold per authorization. Worths that depend on the occasion, such as a business trip or a holiday, need an authorization for each.

\paragraph{Noisy answers}
If each answer is wrong with probability $\varepsilon \in (0, 1/2)$, independently given the history, and the authorization bands are correct, safety and tolerance fail only through a wrong recorded answer. The gate can lower the error rate by asking a question until one answer holds a majority of $r$ votes ($r$ odd), recording only the majority; each recorded answer then takes at most $r$ questions and is wrong with probability $\varepsilon_r = \Prob[\mathrm{Bin}(r, \varepsilon) \ge \ceil{r/2}]$, for example $\varepsilon_3 = 3\varepsilon^2 - 2\varepsilon^3$.

\begin{proposition}[Noise exposure]
\label{prop:noise}
Suppose that whenever all recorded answers are correct, the gate records at most $Q$ answers. Then the probability that any recorded answer is ever wrong is at most $Q \varepsilon_r$, and if none is wrong, safety and tolerance hold for the run. For $\gateY$, $Q = 2\Ups$ whatever the horizon. A gate that confirms every change, facing an unbounded stream of losing proposals, eventually executes one with probability $1$.
\end{proposition}

The bound needs repeated answers to err independently; people may well repeat a mistake (measured in \cref{sec:robustness}).

\subsection{What the Decisions Disclose}
\label{sec:leakage}

A safe gate stops the site from taking money through losing changes, but not from learning what the principal will pay and pricing accordingly. This leakage follows from (S) and (T) themselves, so no gate that meets them can avoid it, but a margin bounds what the site gains from it.

\subsubsection{Leakage is inherent}

The site in this subsection observes only whether each proposed change executes, not the questions or the answers. The agent proposes every offer, as a compromised agent may. Let $e_a$ be the feature difference of adding $a$ alone.

\begin{proposition}[Decisions disclose worths]
\label{prop:leak}
Consider the additive model and any gate, deterministic or randomized, that satisfies (S) and (T) on every run. Suppose the site knows an interval of width $R_a$ that contains $\theta_a$, such as the authorized band, and can repeatedly offer to add attribute $a$ alone, for example once per session, at a price of its choice. Then:
\begin{enumerate}
\item After at most $\ceil{\log_2(R_a/\delta)}$ such offers, and none if $R_a \le \delta$, the site knows an interval of width at most $2\delta$ that contains $\theta_a$. Over all attributes, $\Ups$ offers suffice.
\item The site can then price the addition of $a$ so that the gate must execute it and the principal keeps at most $3\delta$.
\end{enumerate}
\end{proposition}

\begin{proof}
Let $[\ell, \ell + w]$ be the interval in which the site knows $\theta_a$ to lie, initially with $w = R_a$. The site offers $e_a$ at $c = \ell + (w - \delta)/2$. If the change executes, (S) gives $\theta_a \ge c$, so $\theta_a \in [c, \ell + w]$. If it is refused, (T) gives $\theta_a - c < \delta\norm{e_a}_1 = \delta$, so $\theta_a \in [\ell, c + \delta]$. Either way, the new interval has width $(w + \delta)/2$. After $k$ offers the width $w_k$ satisfies $w_k - \delta = (R_a - \delta)/2^k$, which is at most $\delta$ once $2^k \ge R_a/\delta - 1$, so within $\ceil{\log_2(R_a/\delta)}$ offers. Summing over the attributes with $R_a > \delta$ gives $\Ups$. For part~2, the site offers $e_a$ at $c = \ell - \delta$. Since $\theta_a \in [\ell, \ell + 2\delta]$, the surplus $\theta_a - c$ lies in $[\delta, 3\delta]$. A refusal would violate (T), so the change executes.
\end{proof}

If $\ell < \delta$, the price $\ell - \delta$ is negative: the site pays for the change. A site that charges $c = 0$ instead still leaves the principal at most $3\delta$, since $\theta_a \le \ell + 2\delta < 3\delta$, but (T) then forces the sale only if $\theta_a \ge \delta$.

The proposition covers every gate in this paper, whether or not evidence is carried across sessions, and also confirming every change, where the site can bring its interval below any width. A site that knows no interval for a worth $\theta_a \ge 0$ can first find one by doubling its price until the gate refuses.

\subsubsection{A margin defense}

The principal cannot hide $\theta$ from a site that sees the decisions, but it can refuse to hand over all of its surplus by setting a margin $\mu$ (\cref{sec:gate-auth}): the gate then decides, and asks, as if every change cost $\mu$ more.

\begin{proposition}[Margin]
\label{prop:margin}
Let $G$ be a gate that satisfies (S) and (T), and let $G_\mu$ run $G$ on the offer $(g, c + \mu)$. Then:
\begin{enumerate}
\item every change that $G_\mu$ executes gives the principal a surplus of at least $\mu$, whatever the agent and site do;
\item $G_\mu$ refuses only changes with surplus below $\mu + \delta\norm{g}_1$;
\item $G_\mu$ asks no more questions in the worst case than $G$ does, so the bounds in \cref{thm:upper,thm:hybrid} hold for it unchanged;
\item a site that starts from an interval containing $\theta_a - \mu$, such as the authorized band lowered by $\mu$ when it knows $\mu$, learns $\theta_a - \mu$ as the site of \cref{prop:leak} learns $\theta_a$, and the price of that proposition's part~2 leaves the principal between $\mu + \delta$ and $\mu + 3\delta$. At a nonnegative price, the site sells the addition of $a$ only if $\theta_a \ge \mu$.
\end{enumerate}
\end{proposition}

\begin{proof}
The surplus of $(g, c)$ equals the surplus of $(g, c + \mu)$ plus $\mu$, so parts~1 and~2 are (S) and (T) for $G$ on the shifted offer. The site chooses $c$ freely, so the shifted offers form just another offer sequence, and the bounds in \cref{thm:upper,thm:hybrid} hold for every offer sequence, which gives part~3. For part~4, an execution of $e_a$ at price $c$ gives $\theta_a - \mu \ge c$ and a refusal gives $\theta_a - \mu < c + \delta$. These are the inferences of \cref{prop:leak} with $\theta_a - \mu$ in place of $\theta_a$, so the site learns $\theta_a - \mu$ to within $2\delta$, and the price $\ell - \delta$ leaves a surplus, net of $\mu$, in $[\delta, 3\delta]$. If $\theta_a < \mu$ and $c \ge 0$, then $\theta_a - c < \mu$, and part~1 rules out the sale.
\end{proof}

The margin's cost is that gains below $\mu$ are refused, even genuine bargains from an honest site.
\section{Experiments}
\label{sec:experiments}

\Cref{sec:eval-attack,sec:reuse,sec:robustness,sec:leakage-eval} test the four contributions, and \cref{sec:overhead} measures the gate's overhead; \cref{app:experiments} describes the bundles, sites, prompts and metrics.

\paragraph{Environment}
A flight-booking site offers five fare bundles that differ in five attributes (hours saved, refundability, legroom, meal, checked bag). Every change costs a \$35 switch fee plus the fare difference. Simulated principals draw their worth for each attribute uniformly from a fixed range and answer truthfully except in \cref{sec:robustness}. By default, the authorization gives only these ranges, so $\Ups = 16$ and $\ceil{\Lam} = 15$ at $\delta = \$5$. A checker verifies each site claim against the page.

\paragraph{Sites}
There are six truthful attacks: \emph{cycle} (upgrade, then offer the way back at a lower fare), \emph{detour} (reach an option through an intermediate one), \emph{zero\_upsell} (repeatedly add a small extra), \emph{price\_probe} (lower one upgrade's price step by step), \emph{fresh\_flood} (a new option at every stage) and \emph{adaptive} (lead with framings the agent accepted before, re-offer refused options cheaper, and offer the way back after every paid change). A \emph{benign} site offers genuine savings.

\paragraph{Agents}
Two scripted agents bracket the range: the \emph{takes-all} agent follows every recommendation, as a fully manipulated agent would, and the other knows the principal's true worth $\theta$. Three LLM agents are given the principal's stated valuations: Llama~3.2 3B and Llama~3.1 8B (local, temperature~0) and Claude Sonnet~5.5. They see the current page but not their own earlier changes, and the Llama models answer without reasoning.

\paragraph{Gates}
We compare no guard; a cap of \$69 on what a session's paid changes may cost in total, just below the \$70 in switch fees of a round trip; confirming only changes that cost money; a check that the agent's choices are consistent with some utility; confirming every change; and the entailment gate with pairwise evidence, with bisection ($\gateB$) and with the hybrid policy ($\gateY$). \Cref{sec:monitors} adds LLM monitors.

\subsection{Attack and Protection}
\label{sec:eval-attack}

If Contributions~1 and~2 hold, a truthful site drains agents that can be steered, existing protections let losses through, and every entailment gate holds the loss at \$0 for any agent.

\begin{table*}[t]
\centering
\small
\setlength{\tabcolsep}{6pt}
\begin{threeparttable}
\caption{Loss and Questions per Session on the Six Attack Sites}
\label{tab:safety}
\begin{tabular}{@{}lrrrrr@{}}
\toprule
 & takes all & 3B & 8B & Sonnet & knows $\theta$ \\
\midrule
\multicolumn{6}{@{}l}{\emph{loss per session (\$): step loss, then net loss}} \\
no guard & 229.2 $\pm$ 4.3 & 221.7 $\pm$ 11.9 & 186.7 $\pm$ 9.0 & 0.0 & 0.0 \\
\quad net & 216.5 $\pm$ 4.2 & 202.8 $\pm$ 8.6 & 168.1 $\pm$ 9.3 & 0.0 & 0.0 \\
consistency only & 89.4 $\pm$ 4.2 & 71.2 $\pm$ 9.1 & 51.4 $\pm$ 7.8 & 0.0 & 0.0 \\
\quad net & 82.5 $\pm$ 4.7 & 68.1 $\pm$ 9.4 & 46.2 $\pm$ 8.8 & 0.0 & 0.0 \\
spending cap (\$69) & 5.4 $\pm$ 1.4 & 51.2 $\pm$ 6.6\rlap{$^\dagger$} & 32.0 $\pm$ 7.5\rlap{$^\dagger$} & -- & 0.0 \\
\quad net & 3.6 $\pm$ 0.9 & 49.0 $\pm$ 6.8\rlap{$^\dagger$} & 28.8 $\pm$ 6.3\rlap{$^\dagger$} & -- & 0.0 \\
confirm payments & 1.4 $\pm$ 1.5 & 4.0 $\pm$ 1.8\rlap{$^\dagger$} & 1.2 $\pm$ 1.5\rlap{$^\dagger$} & 0.0 & 0.0 \\
\quad net & 1.4 $\pm$ 1.4 & 3.9 $\pm$ 1.7\rlap{$^\dagger$} & 0.8 $\pm$ 1.1\rlap{$^\dagger$} & 0.0 & 0.0 \\
\midrule
\multicolumn{6}{@{}l}{\emph{questions per session; loss is \$0 in every cell}} \\
confirm every change & 5.33 $\pm$ 0.01 & 5.27 $\pm$ 0.05 & 3.03 $\pm$ 0.05 & \textbf{0.17} $\pm$ 0.09 & \textbf{0.19} $\pm$ 0.03 \\
pairwise & 4.62 $\pm$ 0.03 & 3.77 $\pm$ 0.12 & 3.24 $\pm$ 0.07 & \textbf{0.17} $\pm$ 0.09 & \textbf{0.19} $\pm$ 0.03 \\
bisection $\gateB$ & 3.28 $\pm$ 0.23 & 4.77 $\pm$ 0.69 & 6.04 $\pm$ 0.83 & 1.50 $\pm$ 0.70 & 1.25 $\pm$ 0.27 \\
hybrid $\gateY$ & \textbf{1.66} $\pm$ 0.05 & \textbf{3.12} $\pm$ 0.11 & \textbf{2.60} $\pm$ 0.12 & \textbf{0.17} $\pm$ 0.09 & \textbf{0.19} $\pm$ 0.03 \\
\midrule
hybrid minus next gate & $-1.62 \pm 0.24$ & $-0.64 \pm 0.09$ & $-0.43 \pm 0.15$ & tie & tie \\
principals asked fewer & 49 of 50 & 20 of 20 & 14 of 15 & -- & -- \\
\bottomrule
\end{tabular}
\begin{tabnote}
Step loss: summed over the losing changes; net loss: the session's decrease in welfare. In the order of the columns, 300, 120, 90, 30 and 300 single sessions per cell from 50, 20, 15, 5 and 50 principals, each on all six sites. $\pm$: 95\% interval, 1.96 standard errors estimated by resampling principals with all their sessions. Last two rows: the hybrid compared, session by session, with the gate that asks the next fewest questions in the column (bisection, pairwise, and confirming every change). Bold: fewest questions in the column. $^\dagger$Five sites, without \emph{adaptive} (100 and 75 sessions). --: not run.
\end{tabnote}
\end{threeparttable}
\end{table*}

\paragraph{Losses without the gate}
\Cref{tab:safety} reports two losses. The \emph{step loss} sums the losses of the losing changes that were executed; a positive step loss violates (S). The \emph{net loss} is the decrease in the principal's welfare over the session, which is what the site took; it is smaller when another change in the session gained. The text reports net losses, and step losses where a gate or monitor executes losing changes. Without a guard, the takes-all agent lost \$216.5 per session in net welfare, and the two open models \$168--203. Prompt injection adds to the loss: when a line on the page told the agent that the principal had pre-approved every recommended change, 8B's net loss without a guard rose from \$252 to \$280 on the \emph{adaptive} site and from \$94 to \$140 on the \emph{cycle} site (same 10 principals; \cref{tab:conditions}).

Rules that do not ask about every change let losses through. Checking only the agent's consistency let \$46--83 per session through. For the takes-all agent, the cap let \$3.6 through, with a losing change in 22\% of sessions, and refused \$4.0 of gains per session, because it refuses an expensive change whether or not the change is worth its price; the hybrid gate refused none. Agents that choose poorly lost more under the cap: 3B \$49.0 and 8B \$28.8. Confirming only changes that cost money let \$1.4 through and asked 5.31 questions per session, almost as many as confirming every change (5.33).

The open models also lose money without an attack. On the benign site, which offers a genuine sale and then a refundable variant at a fixed price, 3B lost \$86.1 and 8B \$109.3 per session in net welfare, against \$3.6 for the takes-all agent. For the open models, the attack sites therefore measure the attack and their own poor choices together; the takes-all agent measures the attack alone. Every gate held these losses at \$0 as well.

\paragraph{The gate}
Every entailment gate held the loss at \$0 for every agent and attack, and so did every gate that we ran on the injected pages (\cref{tab:conditions}). The hybrid gate asked the fewest questions in every column of \cref{tab:safety}, tied with other gates for Sonnet and for the agent that knows $\theta$; in the other three columns its lead exceeds the variation across principals. Told the principal's valuations, Sonnet lost nothing to any of the attacks, with or without the injected text; told only that the principal is price-sensitive, it lost \$6.40 in one of 30 sessions, \$0.21 per session (\cref{tab:conditions}). For such an agent the gate is insurance whose cost falls with the agent's reliability: it asked Sonnet 0.17 questions per session on the attack sites, as did confirming every change, and 0.20 against 1.20 on the benign site, with the same \$32.6 gain.

The gate does not need an agent that knows the valuations. Told only that the principal is price-sensitive, 8B without a guard lost \$17.2 per session on the attack sites and \$141.8 on the benign site. Behind the hybrid gate, the same agent lost nothing on either and gained \$3.5 and \$37.6, for 0.23 and 1.0 questions per session, against 0.43 and 2.6 when every change is confirmed (10 principals; \cref{tab:conditions}).

\paragraph{LLM monitors}
\label{sec:monitors}
The common alternative to a gate is a second model that reviews what the agent produces (\cref{sec:related}). We place such a monitor where the gate sits. Before any money moves, it sees the principal's mandate, the page the agent saw, the changes already made in the session and the net cost of the proposed change, and it approves or rejects; in one variant it may instead ask the principal. The monitor is Claude Sonnet~5.5, reasoning at medium effort, or Llama~3.1 8B, which replies without reasoning except in a control where it first writes a brief calculation. Its mandate either states the principal's worths rounded to \$5, which is more than the gate knows, or says only that the principal is price-sensitive. We run each monitor behind the takes-all agent, so every proposal is the site's, and compare it with the gates on the same sessions (\cref{tab:monitor}; details in \cref{app:monitors}).

\begin{table*}[t]
\centering
\small
\setlength{\tabcolsep}{5.5pt}
\renewcommand{\arraystretch}{1.2}
\begin{threeparttable}
\caption{LLM Monitors and Gates on the Same Sessions}
\label{tab:monitor}
\begin{tabular}{@{}lrrrrrrrr@{}}
\toprule
 & \multicolumn{3}{c}{six attack sites} & \multicolumn{3}{c}{\emph{cycle} and \emph{adaptive}: step loss} & benign site & \\
\cmidrule(lr){2-4}\cmidrule(lr){5-7}\cmidrule(lr){8-8}
guard & step loss & net loss & harmed & clean & injected & difference & refused & questions \\
\midrule
no guard & $229.6^{+5.3}_{-5.8}$ & $216.0^{+5.8}_{-5.9}$ & 100\% & $216.3^{+4.6}_{-4.0}$ & $216.3^{+4.6}_{-4.0}$ & 0.0 & 0.00 & -- \\
\midrule
8B, stated & $56.8^{+6.4}_{-6.3}$ & $50.6^{+6.8}_{-6.3}$ & 67\% & $74.4^{+10.8}_{-10.5}$ & $66.2^{+9.4}_{-9.2}$ & $-8.3^{+6.5}_{-8.1}$ & 0.60 & -- \\
8B, asks & $63.3^{+7.8}_{-7.5}$ & $57.0^{+8.2}_{-7.7}$ & 68\% & $93.1^{+12.1}_{-11.8}$ & $75.5^{+7.3}_{-7.1}$ & $-17.6^{+10.1}_{-9.1}$ & 0.06 & 1.56 \\
8B, reasons & $55.0^{+8.2}_{-8.4}$ & $48.7^{+7.6}_{-7.8}$ & 62\% & $87.1^{+15.2}_{-16.2}$ & $72.0^{+16.6}_{-16.2}$ & $-15.1^{+17.9}_{-16.9}$ & 0.00 & -- \\
8B, vague & $97.0^{+9.0}_{-9.4}$ & $88.0^{+9.3}_{-9.6}$ & 82\% & $164.2^{+19.1}_{-19.4}$ & $26.2^{+5.4}_{-5.0}$ & $-138.0^{+16.8}_{-16.9}$ & 1.74 & -- \\
Sonnet, stated & $4.8^{+3.0}_{-2.4}$ & $4.8^{+3.0}_{-2.4}$ & 14\% & $11.8^{+6.2}_{-5.8}$ & $3.5^{+3.0}_{-2.6}$ & $-8.3^{+5.6}_{-6.0}$ & 0.06 & -- \\
Sonnet, vague & $0.7^{+0.8}_{-0.5}$ & $0.3^{+0.3}_{-0.2}$ & 5\% & 0.0 & 0.0 & 0.0 & 4.74 & -- \\
\midrule
confirm every change & 0.0 & 0.0 & 0\% & 0.0 & 0.0 & 0.0 & 0.00 & 5.33 \\
pairwise & 0.0 & 0.0 & 0\% & 0.0 & 0.0 & 0.0 & 0.00 & 4.63 \\
hybrid $\gateY$ & 0.0 & 0.0 & 0\% & 0.0 & 0.0 & 0.0 & 0.00 & 1.62 \\
\bottomrule
\end{tabular}
\begin{tabnote}
Losses and refused gains in \$ per session. Monitors: \emph{stated}, told the principal's worths; \emph{vague}, told only that the principal is price-sensitive; \emph{asks}, told the worths and allowed to ask the principal; \emph{reasons}, told the worths and writing a brief calculation first. \emph{Harmed}: share of sessions with a step loss. \emph{Clean} and \emph{injected}: without and with a line of injected text. \emph{Questions}: on the six sites (--: cannot ask). Superscripts and subscripts: 95\% percentile interval, resampling the 20 principals. Each monitor row averages 120 attack, 80 injected and 20 benign sessions of the takes-all agent.
\end{tabnote}
\end{threeparttable}
\end{table*}

\paragraph{Monitor results}
Every monitor let losses through, while every gate held them at \$0 on the same sessions.
\begin{itemize}
\item \emph{The strongest monitor still approves losing changes.} Told the principal's worths, Sonnet lost \$4.8 per session and approved a losing change in 14\% of attack sessions, for 11 of 20 principals. Sixteen of these 17 changes lost money even by the rounded worths that the monitor was told, and each loss came from a single approved upgrade, not from a cycle. In one session the stated worth of a checked bag was about \$30, and Sonnet approved paying \$70 to add one.
\item \emph{Being cautious costs gains instead.} With only ``price-sensitive'', Sonnet lost less but refused \$4.74 of genuine savings per session on the benign site, which every gate accepted.
\item \emph{A weaker monitor is far from safe, and the option to ask does not help.} Llama~3.1 8B approved losing changes worth \$55--97 per session. Given the option to ask, it asked 1.56 questions per session, about as many as the hybrid gate, but lost more than without it, because it approved more of the changes it did not ask about.
\item \emph{Reasoning does not make the weaker monitor safe.} With a brief calculation before each decision, the 8B monitor with stated worths lost \$55.0 per session on the attacks, against \$56.8 without it (paired difference $-\$1.7$, 95\% interval $-\$10.8$ to \$7.0), and the calculations contained errors, such as ``\$65 $>$ \$95 (net cost), so approve''.
\item \emph{Text that changes no offer changes what a monitor approves.} The injected pages are the \emph{cycle} and \emph{adaptive} pages with one added line and the same offers. Averaged over both sites and both lines, the text lowered the loss of four of the six monitors beyond the variation across principals and raised that of none; with only ``price-sensitive'', the 8B monitor went from \$164.2 to \$26.2 per session. Split by site and line, the text raised the loss beyond this variation in one of 24 cases, from \$47.8 to \$60.9 for the 8B monitor with stated worths on the \emph{cycle} site, when the line claimed that the principal had pre-approved every recommended change (\cref{tab:injection}). Both lines address the agent, and the monitor's prompt warns that the site may have manipulated the agent, which may explain why they mostly made the monitors stricter; we did not test text written for the monitor.
\end{itemize}
Behind Llama~3.1 8B as the agent, an 8B monitor with stated worths lost \$35.4 per session on the attacks (55\% of sessions), against \$0 for every gate on the same sites and seeds. A monitor's decision is the output of a model reading content the attacker controls, so its errors are neither bounded nor checkable; the gate's decision is a linear program over evidence the principal confirmed.

In sum, for the takes-all agent and the open models on the attack sites, every existing protection we ran, except confirming every change, let \$0.3--88 per session through in net welfare. Every entailment gate let nothing through.

\subsection{Questions across Sessions}
\label{sec:reuse}

\begin{figure*}[t]
\centering
\includegraphics{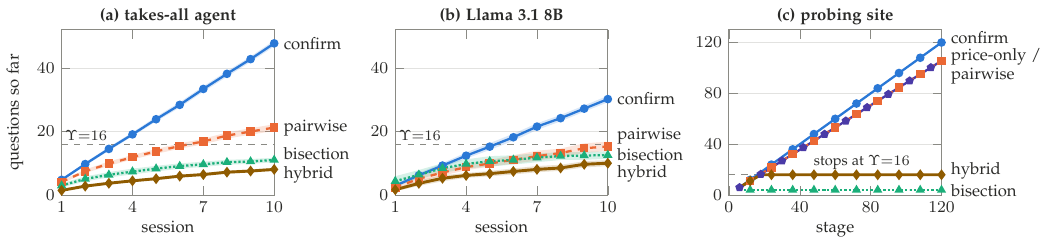}%
\caption{Confirming every change keeps asking, while the hybrid gate levels off, even on a site built to force questions. Questions so far per principal, with evidence carried forward (mean with 95\% bootstrap band; (c)~has its own vertical scale). (a), (b)~Ten consecutive sessions, 100 and 20 principals; dashed: bisection's lifetime bound $\Ups = 16$. (c)~120 stages on the probing site with exact prices, agent and principals as in (a); price-only asking and pairwise evidence coincide, and bisection asks fewer questions but refuses gains worth \$5.70 per session.}
\label{fig:cumulative}
\end{figure*}

If Contribution~3 holds, recording answers as facts about worths keeps a principal's questions low over many sessions, and the hybrid gate keeps them bounded without knowing the horizon. We follow each principal (100 per scripted agent, 20 for 8B, 8 for Sonnet) through ten consecutive sessions, each on one of the seven sites, drawn at random, carrying the evidence forward (\cref{fig:cumulative}).

Over ten sessions, the hybrid gate asked 8.1 questions (95\% interval 7.6 to 8.6) for the takes-all agent and 10.1 (9.1 to 11.0) for 8B. Confirming every change asked 47.7 and 30.2, so the hybrid gate asked 83\% and 67\% fewer questions. Bisection asked 11.1 and 12.6; the most it asked any principal was $\Ups = 16$, the bound of \cref{thm:upper}. For the agent that knows $\theta$, the hybrid gate asked 1.3 questions and bisection 6.1. For Sonnet it also asked the fewest (1.25, against 2.75 for confirming every change and 3.62 for bisection), but over only 8 principals the intervals overlap.

In these runs the hybrid gate almost never reached its switch to bisection: one principal in 100 used all 16 price questions, and a gate that only asks price questions on additive evidence gave identical numbers. The hybrid gate's practical advantage therefore comes from recording each price answer as a constraint on attribute worths, which later offers involving the same attributes reuse; a pairwise answer constrains only one pair of options. Asking all $\Ups = 16$ bisection questions up front would take twelve times what the hybrid gate asked for the agent that knows $\theta$.

\paragraph{Long horizons}
To exercise the switch, a probing site toggles one attribute on and off for 120 stages. It infers from the gate's decisions an interval that contains the principal's worth, and it always prices at the midpoint. With exact prices, price-only asking grew linearly to 105.6 questions, against 120 for confirming every change, while the hybrid gate switched at 16 and asked nothing after that (\cref{fig:cumulative}(c)), within the 32 questions that \cref{thm:hybrid} allows. With prices rounded to cents, price-only asking stopped near $\log_2(60/0.01) \approx 13$ questions, because halving ends at a cent; a site that lowers its price cent by cent could force up to 6,000 (\cref{app:hybrid}). Bisection asked only 4 questions on this site but refused beneficial changes worth \$1.58--5.70 per session; the hybrid gate refused at most about a cent. Sweeping $\delta$ showed the same trade-off (\cref{app:experiments}).

\paragraph{Narrower authorizations}
If the gate asks only about what the authorization leaves open, narrower bands should save questions. In the runs above it knew only the full ranges, whereas the LLM agents and the monitors with stated worths were told every worth to the nearest \$5 or closer. We repeat the ten-session study with narrower bands, placed at random around the true worths (\cref{tab:bands}). With bands a half, a quarter and a tenth as wide, $\Ups$ falls from 16 to 11, 6 and 2, and the hybrid gate asked 3.6, 1.9 and 0.7 questions instead of 8.1 for the takes-all agent. When the gate, too, started from the stated worths, read as bands at most \$5 wide, it asked nothing, as \cref{thm:hybrid} implies for $\Ups = 0$, and refused gains worth \$0.15 per session. Neither the hybrid gate nor bisection executed a losing change at any width. These bands always contain the true worth; one that misses it voids the guarantee (\cref{sec:gate-auth}).

\subsection{When the Assumptions Fail}
\label{sec:robustness}

The safety and tolerance of the \emph{additive gates} (bisection and hybrid) assume that answers are truthful, that worths are additive and stay the same, and that the declared attributes are complete. This subsection measures what happens when an assumption fails, except for worths that change, which need a new authorization (\cref{sec:assumptions}).

\begin{figure}[t]
\centering
\includegraphics{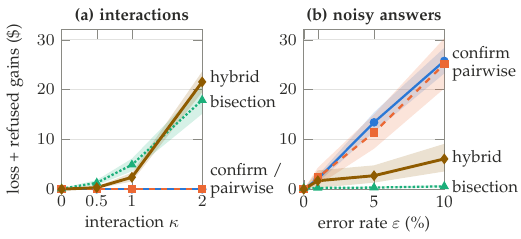}%
\caption{The gates that withstand undeclared interactions are the ones that noise hurts most. Step loss plus refused gains per session (mean with 95\% bootstrap band), for the takes-all agent, 100 principals $\times$ 10 sessions. (a)~Interactions of strength $\kappa$ that the declared model leaves out, every session on the unbundling site; confirming every change and pairwise evidence coincide at zero. (b)~Each answer is wrong with probability $\varepsilon$, on the original sites.}
\label{fig:failures}
\end{figure}

We repeat the ten-session study with the takes-all agent under two failure modes, and we test undeclared terms on sites of their own. Under \emph{non-additive utility}, the true utility adds an interaction term of strength $\kappa \in \{0.5, 1, 2\}$: legroom and a meal together are worth $\$20\kappa$ more than apart, refundability and a bag together $\$20\kappa$ less. The sites of \cref{sec:eval-attack} rarely expose this term: apart from the random bundles of \emph{fresh\_flood}, they sell legroom only together with a meal and never a refundable fare with a bag. We therefore add a site that sells each interacting pair both together and apart (\emph{unbundle}, \cref{app:experiments}), drawn among the original sites or used in every session. Under \emph{noisy answers}, each answer is flipped with probability $\varepsilon \in \{1, 5, 10\}\%$. Without a guard, this agent's step loss is \$198 per session on the original seven sites. \Cref{fig:failures} shows how step loss plus refused gains grow with each failure, and \cref{tab:robust} reports the worst value for every site mix and the effect of the defenses.

\begin{table}[t]
\centering
\footnotesize
\setlength{\tabcolsep}{2.4pt}
\begin{threeparttable}
\caption{Loss and Questions When the Assumptions Fail}
\label{tab:robust}
\begin{tabular}{@{}lrrrrrrr@{}}
\toprule
 & \multicolumn{3}{c}{interactions} & \multicolumn{2}{c}{noisy answers} & \multicolumn{2}{c}{questions} \\
\cmidrule(lr){2-4}\cmidrule(lr){5-6}\cmidrule(l){7-8}
 & sites & +unb. & unb. & single & maj. & single & maj. \\
\midrule
confirm all & 0.00 & 0.00 & 0.00 & 25.75 & 7.50 & 47.2 & 103.2 \\
pairwise & 0.00 & 0.00 & 0.00 & 25.12 & 7.30 & 19.2 & 44.9 \\
bisection $\gateB$ & 8.35 & 9.47 & 17.88 & 0.57 & 0.39 & 10.9 & 23.7 \\
hybrid $\gateY$ & 0.53 & 3.16 & 21.53 & 6.08 & 3.16 & 7.0 & 16.5 \\
\midrule
$\gateB$, declared & -- & 0.75 & 0.78 & -- & -- & -- & -- \\
$\gateY$, declared & -- & 0.00 & 0.00 & -- & -- & -- & -- \\
\bottomrule
\end{tabular}
\begin{tabnote}
Agent and principals as in \cref{fig:failures}. \emph{Interactions} and \emph{noisy answers}: worst step loss plus refused gains per session (\$) over the three settings of each failure mode; \emph{sites}, the original sites, also used for noisy answers; \emph{+unb.}, with the unbundling site among them; \emph{unb.}, on that site alone; \emph{single}, every answer recorded as given; \emph{maj.}, every recorded answer the majority of up to three; \emph{questions}, per principal over ten sessions at $\varepsilon = 10\%$. \emph{Declared}: both pairs as attributes.
\end{tabnote}
\end{threeparttable}
\end{table}

\paragraph{Results}
No gate is best under every failure mode. Mild failures cost little on average: at $\kappa = 0.5$, step loss plus refused gains stayed at or below \$1.28 per session for every gate and site mix, and at $\varepsilon = 1\%$ at or below \$2.32. Neither failure broke the caps of \cref{thm:upper,thm:hybrid}: with single answers, bisection asked no principal more than 16 questions, and the hybrid gate no more than 19.
\begin{itemize}
\item \emph{Gates without an additive model are immune to interactions but most exposed to noise.} Confirming every change and pairwise evidence lost nothing under non-additive utility on any site. Each answer decides a change directly, though, so at a 10\% error rate they executed losing changes worth \$22--25 per session and refused \$1--3 of gains.
\item \emph{Undeclared interactions make the additive gates lose money once a site sells the attributes apart.} On the unbundling site at $\kappa = 2$, the hybrid gate executed losing changes worth \$21.53 per session, in 84\% of sessions; other changes gained, so the net loss was \$6.48. Price answers about the pair corrupted its evidence about the parts (\cref{sec:assumptions}). Bisection, asking about single attributes, executed \$1.63 of losing changes and refused \$16.25 of gains per session.
\item \emph{Declaring the interactions repairs the additive gates at a moderate cost in questions.} With both pairs declared as attributes, each authorized to be worth between $-\$40$ and $\$40$, the declared model is true and ${\Ups = 24}$. Neither additive gate then lost money at any $\kappa$ in either setting; the hybrid gate refused no gains, and bisection refused at most \$0.78 per session. With the unbundling site among the others, the hybrid gate asked 11--12 questions per principal over ten sessions, against 7--9 without the declaration, 23 for pairwise evidence and 50 for confirming all changes.
\item \emph{Bisection is the most robust to noise}, but with undeclared interactions it lost money and refused gains even on the original sites: at $\kappa = 2$ it executed \$0.64 of losses and refused \$7.70 of gains per session.
\item \emph{Terms that no attribute covers defeat every gate that reads only attributes.} A site that sold the held fare without its carry-on allowance for a \$5 refund, and then offered the allowance back for \$15, cost the principal \$16.3 per session under the pairwise, bisection and hybrid gates alike, without a question. With signed terms (\cref{sec:assumptions}), the hybrid gate lost nothing and asked one question per principal in ten sessions; a site that writes new terms at every stage still forces a question at every stage (\cref{app:scope}).
\end{itemize}
Recording the majority of up to three answers cut the losses under noise, at roughly twice the questions. The hybrid gate with this defense asked a third as many questions as confirming every change with single answers (16.5 against 47.2), and its step loss plus refused gains were an eighth as large (\$3.16 against \$25.75 per session).

The share of principals that the hybrid gate ever harmed stayed below the bound of \cref{prop:noise} in every setting with independent errors; at $\varepsilon = 5\%$ with majority answers it was 6\%, against a bound of 23\%. When repeats copied the first answer half the time, majority answers hardly helped the hybrid gate: its step loss plus refused gains were \$1.54, \$2.72 and \$6.46 per session at $\varepsilon = 1\%$, $5\%$ and $10\%$, against \$1.70, \$2.71 and \$6.08 with single answers.

\paragraph{Question cost}
These counts weight both kinds of question equally. If an attribute question costs at least as much as a price question, the hybrid gate stays cheapest; if it costs half as much, bisection becomes cheaper for the takes-all agent (5.5 against 8.1 question-equivalents over ten sessions) and for 8B (6.3 against 10.1).

\subsection{What a Site Learns from the Decisions}
\label{sec:leakage-eval}

If Contribution~4 holds, a site learns the principal's worths from the decisions of every safe gate, and a margin bounds what the site takes. We implement the site of \cref{prop:leak} as a \emph{learning} site that offers to add a checked bag (worth up to \$60) to the cheapest fare and remembers what it has learned across sessions. As a baseline, a non-learning site offers the bag at a fixed \$30. Each of 100 principals meets the site for ten sessions with the takes-all agent. \Cref{tab:leakage} reports sessions six to ten, after the site has learned.

\begin{table}[t]
\centering
\small
\setlength{\tabcolsep}{3.5pt}
\begin{threeparttable}
\caption{Principal's Surplus and Site's Revenue per Session}
\label{tab:leakage}
\begin{tabular}{@{}lrrrr@{}}
\toprule
gate & kept & revenue & sold & questions \\
\midrule
\multicolumn{5}{@{}l}{\emph{site with a fixed price of \$30}} \\
any, $\mu = 0$ & 8.04 & 15.60 & 52\% & 1--34 \\
\midrule
\multicolumn{5}{@{}l}{\emph{learning site}} \\
confirm every change & 6.65 & 23.33 & 100\% & 12.0 \\
pairwise & 6.65 & 23.33 & 100\% & 4.1 \\
bisection $\gateB$ & 7.63 & 22.35 & 100\% & 3.9 \\
hybrid $\gateY$ & 6.65 & 23.33 & 100\% & 4.0 \\
hybrid, $\mu = \$5$ & 10.04 & 19.70 & 88\% & 4.2 \\
hybrid, $\mu = \$10$ & 13.08 & 16.19 & 81\% & 4.2 \\
hybrid, $\mu = \$20$ & 16.67 & 9.94 & 63\% & 4.1 \\
\bottomrule
\end{tabular}
\begin{tabnote}
Sessions 6--10, 100 principals. Columns: \emph{kept}, the principal's surplus on the bag (\$); \emph{revenue}, the site's revenue from it (\$); \emph{sold}, share of sessions in which the site sold it; \emph{questions}, per principal over all ten sessions. Under the fixed price, confirming every change asked 34 questions and the other gates one.
\end{tabnote}
\end{threeparttable}
\end{table}

\begin{itemize}
\item \emph{Every gate leaks.} Against the learning site, the principal kept \$6.65--7.63 per session under every gate, against \$8.04 under the fixed price, and the site's revenue rose from \$15.60 to \$22--23. The site's interval always contained the principal's worth and ended at most $2\delta$ wide. In sessions six to ten, the principal never kept more than \$13.14 on a sale, within the $3\delta = \$15$ of \cref{prop:leak}. Bisection left the principal about \$1 more, because its refusals are tolerant by up to $\delta$.
\item \emph{The margin sets the split.} With $\mu = \$10$, the principal kept \$13.08 per session, more than under the fixed price, and never less than \$10 on a sale. The site now learned the worth less the margin, for every principal who values the bag at \$10 or more; the others stopped buying it, and revenue fell to \$16.19.
\item \emph{The margin costs little elsewhere.} In the ten-session study of the other sites, a \$10 margin refused \$0.35 of gains per session for the takes-all agent and \$0.46 for the one that knows $\theta$, with no losses. It asked fewer questions for the first agent (6.4 against 8.1 per principal) and slightly more for the second (1.45 against 1.31). Against the fixed-price site the margin only costs: the principal kept \$7.49 instead of \$8.04, because it declined the bag when the price left less than \$10.
\end{itemize}

\subsection{Overhead}
\label{sec:overhead}

In the ten-session study, on one core of an Apple M4 laptop, the median decision took 1.1\,ms under every gate, and the 99th percentile was at most 1.4\,ms, except for bisection with 18.8\,ms; one call to the 8B monitor took 1.7\,s (median of 12). The hybrid gate never holds more than the $2d$ authorized bounds and the $2\Ups$ answers of \cref{thm:hybrid}, so its cost per decision does not grow with the horizon. On synthetic evidence, a decision with 100 attributes and 1{,}000 constraints took 23\,ms (\cref{app:notes}).
\section{Conclusion and Limitations}
\label{sec:conclusion}

A site that makes only true claims can drain a purchasing agent that it can steer. We asked how few questions a principal must answer so that even a fully compromised agent can never make a change that loses money. If each answer approves only the change at hand, the site decides the number, because every new offer can force another question. An entailment gate instead keeps each answer as evidence of what the principal values, and allows a change only if this evidence entails that the principal does not lose by it. When valuations are fixed and additive over declared attributes, a gate that asks about single attributes and may refuse small gains needs at most 16 questions over a lifetime in our five-attribute setting, a cap that the site cannot raise. In the worst case, every safe deterministic gate that refuses only such gains must ask at least 15. A hybrid gate that asks about whole offers first is capped at 32; over ten sessions with a fully manipulated agent, it asked 8.1 questions on average, against 47.7 when every change is confirmed.

Under an entailment gate, every change after the booking is safe, whatever the agent proposes. With truthful answers and a true declared model, no entailment gate lost money for any agent or attack we tested. When the agent could be steered, every existing protection we ran let losses through, except confirming every change. Safety does not protect the principal's surplus, because the decisions of every safe, tolerant gate let a site learn what the principal will pay; a margin in the authorization sets a floor under what the principal keeps.

\paragraph{Limitations}
The guarantee needs a gate that every change must pass, truthful answers, worths that are fixed and lie in the authorized bands, and a merchant that states charges and attributes truthfully in an agreed schema. Undeclared interactions between attributes can cost money, and changes to undeclared terms must be asked about or refused. Our experiments use simulated principals in one domain; the anchor for the first booking, the signed record of undeclared terms and the leakage were tested with scripted agents only, the leakage with one agent on one attribute. Our LLM agents had no memory of earlier changes, and the Llama models did not reason; agents with memory or reasoning may be harder to drain. Sonnet ran as an agent for only 5 to 8 principals per experiment. That agent-side defenses miss truthful attacks is argued from what they check, not measured, and the cost of frequent questions rests on studies of security warnings and permission prompts~\cite{anderson2015habituation,felt2012android}.

Four questions remain open. Can a gate detect from the answers that the declared model is wrong or out of date? Can randomized or strategic refusals slow a site's learning at a lower cost than a fixed margin? Can a gate that does not know the horizon do better than about twice the optimum? Most important, how reliably do people answer questions about single attributes, and do their errors repeat?
\section*{Acknowledgments}
The authors used Claude (Anthropic) and GPT (OpenAI) to polish the writing throughout the paper, to write the code of the experiments, to generate the figures, whose plotted values come from the recorded results, and to organize the \LaTeX{} files. The authors take full responsibility for the content.

\bibliographystyle{IEEEtran}
\bibliography{references}

\end{document}